\documentclass[10pt,conference]{IEEEtran}

\usepackage{cite}
\usepackage{amsmath,amssymb,amsfonts}

\usepackage{graphicx}
\usepackage{booktabs}
\usepackage{multirow}
\usepackage{tabularx}
\usepackage{makecell}
\usepackage{colortbl}
\usepackage{float}
\usepackage{url}
\usepackage{textcomp}

\usepackage{xcolor}
\usepackage{csquotes}
\usepackage[many]{tcolorbox}
\tcbuselibrary{theorems,skins,breakable}

\usepackage{fontawesome5}
\usepackage{orcidlink}
\usepackage{comment}
\usepackage{fancybox}
\usepackage{mdframed}

\usepackage{tikz}
\usetikzlibrary{arrows.meta,positioning,calc}

\usepackage{pgfplots}
\pgfplotsset{compat=1.18}
\usepgfplotslibrary{groupplots}

\usepackage{listings}
\usepackage{hyperref}
\usepackage{subcaption}
\usepackage{array}
\usepackage{afterpage}

\lstdefinestyle{ide}{
    language=Python,
    backgroundcolor=\color{gray!5},
    basicstyle=\ttfamily\footnotesize,
    breaklines=true,
    showstringspaces=false,
    commentstyle=\color{green!50!black},
    stringstyle=\color{green!50!black},
    keywordstyle=\color{black}\bfseries,
    numbers=none,
    frame=single,
    rulecolor=\color{gray!30},
    frameround=ffff,
    captionpos=t
}

\definecolor{ChatColor}{RGB}{66,133,244}
\definecolor{DeepColor}{RGB}{178,34,34}

\colorlet{DeepBase}{cyan!80!black}
\colorlet{DeepFill}{cyan!80!black!28}

\colorlet{ChatBase}{orange!90!black}
\colorlet{ChatFill}{orange!90!black!28}

\definecolor{nodeFill}{RGB}{234,242,252}
\colorlet{nodeStroke}{blue!60!black}

\providecommand{\Description}[1]{}

\newtcolorbox{promptcard}[2][]{%
    enhanced,
    colback=blue!3,
    colframe=blue!60!black,
    arc=2pt,
    boxrule=0.6pt,
    left=2mm,
    right=2mm,
    top=1mm,
    bottom=1mm,
    title={#2},
    fonttitle=\bfseries,
    attach boxed title to top center={yshift=-1mm},
    boxed title style={
        colback=blue!60!black,
        colframe=blue!60!black,
        sharp corners,
        boxrule=0pt,
        top=1mm,
        bottom=1mm,
        left=1.5mm,
        right=1.5mm,
        fontupper=\color{white}
    },
    #1
}

\newtcbtheorem{user}
    {\faWeixin{} \footnotesize Prompt}
    {
        colback=blue!5,
        colframe=blue!35!black,
        fonttitle=\footnotesize\bfseries,
        fontupper=\footnotesize
    }
    {th}

\newtcolorbox{colora}{
    enhanced,
    boxrule=0pt,
    frame hidden,
    borderline west={2pt}{0pt}{gray!50!black},
    colback=gray!05!white,
    sharp corners
}

\makeatletter
\newcommand{\linebreakand}{%
  \end{@IEEEauthorhalign}
  \hfill\mbox{}\par
  \mbox{}\hfill\begin{@IEEEauthorhalign}
}
\makeatother

\lstdefinestyle{artifactcode}{
    basicstyle=\ttfamily\scriptsize,
    keywordstyle=\color{blue!65!black},
    stringstyle=\color{teal!60!black},
    commentstyle=\color{gray},
    showstringspaces=false,
    breaklines=true,
    breakatwhitespace=true,
    columns=fullflexible,
    keepspaces=true,
    frame=single,
    rulecolor=\color{gray!35},
    backgroundcolor=\color{gray!5},
    framesep=4pt,
    aboveskip=3pt,
    belowskip=3pt,
    tabsize=2
}

\title{On the Relationship Between Behavioural Instruction Artifacts and Requirements in LLM-Based Systems}

\author{
\IEEEauthorblockN{Hugo Villamizar}
\IEEEauthorblockA{
    \textit{fortiss GmbH}\\
    Munich, Germany\\
    guarinvillamizar@fortiss.org
}
\and
\IEEEauthorblockN{Jannik Fischbach}
\IEEEauthorblockA{
    \textit{Netlight Consulting and fortiss GmbH}\\
    Munich, Germany\\
    jannik.fischbach@netlight.com
}
\and
\IEEEauthorblockN{Andreas Vogelsang}
\IEEEauthorblockA{
    \textit{University of Duisburg-Essen}\\
    Essen, Germany\\
    andreas.vogelsang@uni-due.de
}
\linebreakand
\IEEEauthorblockN{Daniel Mendez}
\IEEEauthorblockA{
    \textit{Blekinge Institute of Technology and fortiss GmbH}\\
    Karlskrona, Sweden\\
    daniel.mendez@bth.se
}
}

\begin{document}

\maketitle


\begin{abstract}
LLM-based systems rely on natural-language instructions incorporated into software artifacts to influence their runtime behaviour. These include prompts embedded in source code, reusable prompt templates, agent role definitions, tool descriptions, and orchestration instructions. Such artifacts may encode behavioural expectations, constraints, and design decisions relevant to software requirements.
The relationship between these instruction artifacts and requirements is not always explicit or direct. While some instructions reflect documented requirements, others support them indirectly or encode implementation decisions without an obvious requirements origin. This raises questions about how requirements engineering should account for these artifacts and their evolution.
This paper aims to strengthen the connection between requirements engineering and the development and evolution of behavioural instruction artifacts in LLM-based systems. This calls for moving beyond the management of individual instructions toward understanding their role in requirements satisfaction and the implications of their evolution for software quality.
We outline research opportunities for understanding the relationships between behavioural instruction artifacts and software requirements, with the aim of supporting their evolution and assessing alignment between requirements and system behaviour in LLM-based systems.
\end{abstract}




\section{Introduction}
\label{sec:introduction} 

An LLM-based system is a software system that incorporates one or more large language models (LLMs) as components to provide some of its functionality. Such systems may also incorporate LLM-based agents that interact with tools, coordinate tasks, or perform actions. In these systems, natural-language instructions guide the operational behaviour of LLMs and their associated agent components. These instructions may be maintained in software repositories as prompts embedded in source code, reusable prompt templates, agent role definitions, tool descriptions, and orchestration instructions. As these artifacts evolve alongside other software components, their modifications may affect the behaviour of the resulting system~\cite{liang2025prompts, tafreshipour2025prompting}.

We refer to these maintained instructions as \emph{behavioural instruction artifacts}. They may encode behavioural expectations, constraints, and design decisions relevant to software requirements, and may themselves serve as requirements specifications when such expectations are not documented elsewhere. Instructions may express requirements, contribute to their operationalisation, or encode implementation decisions whose requirements origins are unclear~\cite{dearstyne2026trace}. Furthermore, behavioural expectations may be distributed across multiple artifacts, complicating the identification of requirements and the assessment of how instruction changes affect their satisfaction.

Existing research provides important foundations for addressing these challenges. Studies have investigated the development, management, and evolution of prompts within software systems~\cite{liang2025prompts, tafreshipour2025prompting, chen2026promptware, villamizar2025prompts}. Complementary research has examined how intended behaviour can be translated into checkable specifications~\cite{lahiri2026intentformalization} and how delegated autonomy can be explicitly specified in agentic systems~\cite{arora2026delegatedautonomy}. However, examining the content and evolution of these artifacts does not, by itself, establish their consequences for software quality.

This paper outlines research opportunities concerning practitioner perspectives, the characterisation of behavioural instruction artifacts, their implementation context, their relationships with software requirements, and the effects of their evolution on software quality. Our goal is to highlight the role of requirements engineering (RE) in managing these artifacts and maintaining alignment between intended and observable system behaviour.

\section{Background}
\label{sec:background}

\begin{figure*}[t]
\centering
\begin{subfigure}[t]{0.48\textwidth}
\centering
\begin{lstlisting}[style=artifactcode,language=Python]
PROMPT_TEMPLATES = [
  "Write a %s review of a %s %s "
  "restaurant, focusing on the %s"
]

prompt = prompt_template % (
    sentiment, price_range, cuisine, focus
)

response = client.chat.completions.create(
    model=model,
    messages=[
        {"role": "user", "content": prompt}
    ]
)
\end{lstlisting}
\caption{Embedded prompt template (Python)}
\label{fig:artifact-embedded}
\end{subfigure}
\hfill
\begin{subfigure}[t]{0.48\textwidth}
\centering
\begin{lstlisting}[style=artifactcode,language=Python]
@tool
def get_weather(
    city: Annotated[
        str, "The city to get the weather for"
    ]
) -> Weather:
    """Get the current weather information
    for a specified city."""
    ...

agent = Agent(
    name="Hello world",
    instructions="You are a helpful agent.",
    tools=[get_weather],
)
\end{lstlisting}
\caption{Tool description (Python)}
\label{fig:artifact-tool}
\end{subfigure}

\vspace{0.7em}

\begin{subfigure}[t]{0.48\textwidth}
\centering
\begin{lstlisting}[style=artifactcode]
analyst:
  role: >
    analyse
  goal: >
    You will distill all arguments from
    all discussion members. Identify who
    said what. You can reword what they
    said as long as the main discussion
    points remain.
  backstory: >
    You are an expert discussion analyst.
\end{lstlisting}
\caption{Agent role and goal instructions (YAML)}
\label{fig:artifact-agent}
\end{subfigure}
\hfill
\begin{subfigure}[t]{0.48\textwidth}
\centering
\begin{lstlisting}[style=artifactcode,language=Python]
spanish_agent = Agent(
    name="spanish_agent", 
    instructions="You only speak Spanish",
)

triage_agent = Agent(
    name="triage_agent",
    instructions="Handoff to the appropriate agent based"
                 "on the language of the request.",
    handoffs=[french_agent, spanish_agent, english_agent],
)
\end{lstlisting}
\caption{Agent orchestration (Python)}
\label{fig:artifact-orchestration}
\end{subfigure}

\caption{Examples of behavioural instruction artifacts from open-source repositories.}
\label{fig:artifact-types}
\end{figure*}

\subsection{Types of Behavioural Instruction Artifacts}
\label{sec:instruction-artifacts}

Behavioural instruction artifacts are maintained as part of the software implementation to guide operational system behaviour, rather than being supplied by users during individual interactions. They may be embedded in source code, stored in configuration files, or maintained as standalone documents. Their identification depends on their intended instructional role and how they are incorporated into system execution, rather than solely on their format or location.

Figure~\ref{fig:artifact-types} presents illustrative examples from open-source repositories~\cite{luo2026immigrantfood, openai2026agents, crewai2026examples}, including embedded prompt templates (Fig.~\ref{fig:artifact-embedded}), natural-language tool descriptions (Fig.~\ref{fig:artifact-tool}), agent role and goal instructions (Fig.~\ref{fig:artifact-agent}), and instructions governing agent coordination and delegation (Fig.~\ref{fig:artifact-orchestration}).

These artifacts may combine task and role directives, behavioural constraints, tool-use guidance, output specifications, and coordination rules. Such components may coexist within a single artifact or be distributed across multiple artifacts. Moreover, documents intended to provide contextual information may also contain explicit or implicit behavioural guidance, making the distinction between instructions and context dependent on how their content is processed and used.

The distinction between behavioural instructions and contextual information may not always be clear. For example, documents describing organisational procedures may implicitly express expectations about how an agent should act, even when they are primarily intended to provide context. Whether such content functions as behavioural guidance may depend on both its intended purpose and the mechanisms through which it is processed and presented to the LLM.

\subsection{Relationships with Software Requirements}
\label{sec:requirements-relationships}

Behavioural instruction artifacts may express requirements or contribute to their operationalisation. Such relationships may occur at different levels of abstraction, from stakeholder and system requirements to detailed software requirements, and may involve architectural or design decisions. Table~\ref{tab:requirements-relationships} illustrates possible relationships using hypothetical requirements paired with instruction excerpts from Fig.~\ref{fig:artifact-types}, alongside a constructed example. These examples represent illustrative rather than verified traceability links.

\begin{table*}[t]
\centering
\caption{Illustrative relationships between behavioural instruction artifacts and software requirements.}
\label{tab:requirements-relationships}

\footnotesize
\renewcommand{\arraystretch}{1.25}

\begin{tabularx}{\textwidth}{
    >{\raggedright\arraybackslash}p{0.12\textwidth}
    >{\raggedright\arraybackslash}p{0.23\textwidth}
    >{\raggedright\arraybackslash}p{0.25\textwidth}
    >{\raggedright\arraybackslash}X
}
\toprule
\textbf{Relationship} &
\textbf{Software Requirement} &
\textbf{Behavioural Instruction} &
\textbf{Interpretation} \\
\midrule

\textbf{Requirements expression} &
The system shall generate discussion summaries that preserve the main arguments and their attribution to individual participants. &
\emph{``Identify who said what. You can reword what they said as long as the main discussion points remain.''}
\par\smallskip
\textit{Source: Fig.~\ref{fig:artifact-agent}} &
The instruction explicitly expresses requirements concerning attribution and content preservation. \\
\midrule

\textbf{Requirements operationalisation} &
The system shall provide users with current weather information for a specified city. &
\emph{``Get the current weather information for a specified city.''}
\par\smallskip
\textit{Source: Fig.~\ref{fig:artifact-tool}} &
The tool description guides the use of a capability that contributes to realising the requirement. \\
\midrule

\textbf{No identified requirements link} &
No corresponding requirement identified. &
\emph{``Return the result as JSON with the fields \texttt{status} and \texttt{confidence}.''}
\par\smallskip
\textit{Source: Constructed example} &
The instruction specifies an output interface decision that may reflect a lower-level requirement, an architectural constraint, or a design decision. Its requirements origin remains unclear. \\
\bottomrule

\end{tabularx}
\end{table*}

These examples are not mutually exclusive: an instruction may express a requirement at one level of abstraction while operationalising another. The absence of an identified link may also reflect incomplete requirements or design documentation. Importantly, identifying requirements-related information and understanding its operationalisation are distinct from assessing requirements satisfaction, which requires evidence beyond the presence of an instruction.

Importantly, identifying requirements-related information and understanding its operationalisation are distinct from assessing requirements satisfaction. Even when an instruction accurately expresses a requirement, evidence about the resulting system behaviour is needed to assess whether that requirement is satisfied.

\subsection{Lifecycle of Behavioural Instruction Artifacts}
\label{sec:instruction-lifecycle}

Behavioural instruction artifacts are created, integrated, evaluated, and modified as LLM-based systems evolve. Table~\ref{tab:instruction-lifecycle} outlines potential lifecycle activities and their relevance to RE. These activities should not be interpreted as established development practices. How developers actually manage these artifacts, and to what extent such activities are performed systematically, remains an empirical question.

\begin{table*}[t]
\centering
\caption{Conceptual lifecycle activities of behavioural instruction artifacts and their relevance to RE.}
\label{tab:instruction-lifecycle}

\footnotesize
\renewcommand{\arraystretch}{1.4}

\begin{tabularx}{\textwidth}{
    >{\raggedright\arraybackslash}p{0.17\textwidth}
    >{\raggedright\arraybackslash}p{0.38\textwidth}
    >{\raggedright\arraybackslash}X
}
\toprule
\textbf{Activity} &
\textbf{Description} &
\textbf{RE Relevance} \\
\midrule

\textbf{Specification} &
Defining the intended purpose, expected behaviour, constraints, and scope of instructions. & Identifying requirements-related expectations and their relationships with existing requirements. \\
\addlinespace[3pt]

\textbf{Design} &
Structuring instructional content, including task directives, roles, constraints, and coordination rules. & Understanding how requirements-related expectations are represented and distributed across instructions. \\
\addlinespace[3pt]

\textbf{Integration} &
Incorporating instructions into source code, templates, agent configurations, tool interfaces, or orchestration workflows. & Identifying dependencies between instructions, software components, and requirements. \\
\addlinespace[3pt]

\textbf{Testing and Validation} & Evaluating system behaviour against expected
outcomes and quality criteria. & Assessing requirements satisfaction and identifying behavioural deviations or regressions. \\
\addlinespace[3pt]

\textbf{Documentation} &
Recording instruction intent, assumptions, rationale, and dependencies. & Making explicit the rationale behind instructions and their relationships with requirements. \\
\addlinespace[3pt]

\textbf{Version Control} &
Recording instruction revisions and their relationships with changes to other artifacts. & Providing a history of changes to support traceability and impact analysis. \\
\addlinespace[3pt]

\textbf{Maintenance and Evolution} &
Modifying instructions in response to observed failures, changing requirements, model updates, or changes to related components. & Assessing and addressing the effects of instruction changes on requirements satisfaction and system behaviour. \\
\addlinespace[3pt]

\textbf{Reuse} &
Adapting and sharing instructions across components, agents, or applications. & Assessing whether reused instructions remain appropriate for different requirements contexts. \\

\bottomrule
\end{tabularx}
\end{table*}

From an RE perspective, introducing or modifying instructions may affect requirements satisfaction even when documented requirements remain unchanged. Similarly, reusing instructions across applications may require reassessing their suitability for different requirements and implementation contexts.

\section{Research Opportunities and Challenges}
\label{sec:oportunities-challenges}

Understanding the relationship between behavioural instruction artifacts and software requirements calls for research that goes beyond analysing instructions in isolation. We identify five complementary research opportunities: investigating practitioner perspectives, characterising these artifacts, understanding their implementation context, investigating their relationships with requirements, and assessing their effects on observable system behaviour.

\subsection{Understanding Practitioner Perspectives}
\label{subsec:practitioner-perspectives}

A first research opportunity concerns understanding how practitioners perceive, develop, verify, and manage behavioural instruction artifacts in LLM-based systems. Although existing research has investigated prompt development and management practices~\cite{liang2025prompts, patkar2024challenges, tafreshipour2025prompting, villamizar2025prompts}, further empirical evidence is needed concerning the broader range of instruction artifacts, particularly in agent-based systems.

Surveys and interviews could investigate practitioners' mental models of these artifacts, their dependencies, and their relationships with software requirements. An important question is to what extent activities such as requirements elicitation, specification, traceability, validation, and change management are performed in practice. Such studies could examine how responsibilities, practices, and challenges vary across practitioners, platforms, and agent frameworks.

A central challenge is distinguishing reported practices from actual development activities, as practitioners may not explicitly identify their work as RE even when performing related tasks. Combining surveys and interviews with repository evidence could provide a more comprehensive understanding of current practices and practitioners' needs.

\begin{mdframed}[
    backgroundcolor=gray!10,
    linewidth=0.5pt,
    innertopmargin=5pt,
    innerbottommargin=5pt,
    innerleftmargin=7pt,
    innerrightmargin=7pt
]
Empirical studies of practitioner perspectives and development practices could reveal how behavioural instruction artifacts are understood and managed, the extent to which RE activities are performed, and where additional methodological and tooling support is needed.
\end{mdframed}

\subsection{Mining and Characterising Behavioural Instructions}
\label{subsec:artifact-characterisation}

A second opportunity concerns understanding how behavioural instruction artifacts are represented, used, and evolved in LLM-based systems. Existing studies have started to mine prompts from software repositories and other sources~\cite{pister2024promptset, tafreshipour2025prompting}, providing initial datasets and insights into their characteristics and evolution. However, a broader understanding of instructions found in agent configurations, tool descriptions, and orchestration mechanisms is still needed.

Research opportunities include developing extraction techniques and datasets that capture the different forms of these artifacts, their instructional components, and revision histories. Such datasets could support empirical investigations into recurring instruction patterns, their distribution across software artifacts, and the nature and frequency of their modifications.

A central challenge is identifying instructional content when instructions are dynamically constructed, distributed across files, or combined with contextual information. Developing representative benchmarks for evaluating extraction and characterisation techniques would provide a foundation for further empirical investigations.

\begin{mdframed}[
    backgroundcolor=gray!10,
    linewidth=0.5pt,
    innertopmargin=5pt,
    innerbottommargin=5pt,
    innerleftmargin=7pt,
    innerrightmargin=7pt
]
Reusable datasets and benchmarks capturing behavioural instruction artifacts and their evolution could provide a foundation for empirical studies of their characteristics, representation, and change patterns.
\end{mdframed}

\subsection{Understanding the Implementation Context}
\label{subsec:implementation-context}

A third opportunity concerns understanding the context in which behavioural instruction artifacts are integrated and used. Examining instructional content alone may be insufficient to understand its role within the system. For instance, a tool description may expose a capability to an agent, but its operational relevance also depends on tool availability, invocation mechanisms, and interactions with other instructions and software components.

Research opportunities include developing approaches to capture and represent the implementation context of these artifacts, including calling code, dependencies, instruction assembly mechanisms, model configurations, available tools, and orchestration workflows. Such representations could support the interpretation of instructions, the analysis of dependencies, and the reproducibility of empirical investigations.

A central challenge is reconstructing this context when instructions are dynamically assembled or processed through platform- and framework-specific mechanisms. Repository evidence alone may be insufficient to determine which instructions are presented to an LLM, how they are combined with contextual information, and under which conditions they are used. Complementing repository analysis with runtime evidence could therefore be necessary.

\begin{mdframed}[
    backgroundcolor=gray!10,
    linewidth=0.5pt,
    innertopmargin=5pt,
    innerbottommargin=5pt,
    innerleftmargin=7pt,
    innerrightmargin=7pt
]
Approaches for capturing and reconstructing the implementation context of behavioural instruction artifacts could support their interpretation, dependency analysis, and reproducible empirical investigations.
\end{mdframed}

\subsection{Recovering Requirements and Managing Relationships}
\label{subsec:requirements-traceability}

A fourth opportunity concerns establishing how behavioural instruction artifacts relate to software requirements. As illustrated in Table~\ref{tab:requirements-relationships}, instructions may express requirements, contribute to their operationalisation, or encode implementation decisions whose requirements origins are unclear. In some systems, instructions may constitute the primary representation of requirements-related expectations.

When requirements are documented separately, recovering relationships with instruction artifacts could support traceability, change-impact analysis, and the identification of inconsistencies. Related research has investigated traceability patterns across artifacts in GenAI systems~\cite{dearstyne2026trace}. When such documentation is unavailable or incomplete, research could investigate how requirements-related information can be recovered from instructions and distinguished from design and implementation decisions.

Beyond recovering requirements-related information, research could investigate its quality by examining the applicability of established requirements quality criteria, such as completeness, consistency, unambiguity, and verifiability, to the expectations expressed within and across behavioural instruction artifacts. A particular challenge is distinguishing deficiencies in the specification of intended behaviour from deficiencies in its operationalisation.

Research is needed to investigate how requirements and their relationships with instruction artifacts can be identified, validated, and maintained throughout system evolution. Challenges include establishing sufficient evidence for meaningful relationships, handling uncertainty, and validating recovered requirements against stakeholder intent. The practical value of such approaches must also be considered in relation to their engineering effort.

\begin{mdframed}[
    backgroundcolor=gray!10,
    linewidth=0.5pt,
    innertopmargin=5pt,
    innerbottommargin=5pt,
    innerleftmargin=7pt,
    innerrightmargin=7pt
]
Approaches for recovering and assessing requirements-related information and maintaining its relationships with behavioural instruction artifacts could support requirements quality assurance, traceability, and change-impact analysis throughout system evolution.
\end{mdframed}

\subsection{Assessing the Effects of Behavioural Instruction Evolution}
\label{subsec:behavioural-evaluation}

A fifth opportunity concerns understanding how behavioural instruction artifacts and their evolution affect observable system behaviour and software quality. Identifying requirements-related information in instructions does not establish that the resulting system satisfies those requirements. Moreover, instruction changes may alter system behaviour without corresponding modifications to documented requirements.

Existing approaches to prompt testing provide useful foundations for evaluating instruction-driven behaviour~\cite{sharma2026promptpexautomatictestgeneration}. However, behavioural outcomes may vary across executions, model versions, and runtime contexts. Interactions among instructions, tools, retrieved information, and conventional software components also complicate the attribution of observed changes to individual artifacts.

Research opportunities include investigating how instruction changes influence requirements satisfaction, which evaluation strategies can detect behavioural regressions, and how evaluation evidence can inform instruction evolution. Such investigations should consider quality attributes beyond functional correctness, including robustness, reliability, and maintainability. A central challenge is connecting observable behaviour to intended requirements rather than evaluating instructions solely in isolation.

\begin{mdframed}[
    backgroundcolor=gray!10,
    linewidth=0.5pt,
    innertopmargin=5pt,
    innerbottommargin=5pt,
    innerleftmargin=7pt,
    innerrightmargin=7pt
]
Requirements-informed behavioural evaluation could help determine whether changes to instruction artifacts preserve intended system behaviour, introduce regressions, or compromise software quality, providing evidence to guide their evolution.
\end{mdframed}

\section{Discussion}
\label{sec:discussion}

Behavioural instruction artifacts challenge the distinction between requirements specification and implementation, as they may simultaneously express behavioural expectations, encode design decisions, and guide system execution. This raises questions about how RE practices should account for artifacts that serve multiple purposes, particularly when separate requirements specifications are incomplete or unavailable.

Our scope concerns instructions governing the operational behaviour of LLM-based applications. Files such as \texttt{AGENTS.md} and \texttt{CLAUDE.md}, when used to instruct external coding agents during software development, fall outside this scope. Nevertheless, similar documents may constitute behavioural instruction artifacts when incorporated into the operation of an application.

Applying established RE practices to these artifacts also introduces engineering effort. Not every instruction warrants explicit traceability, extensive documentation, or dedicated regression testing. The appropriate level of support may depend on the instruction's role, its dependencies, and the potential consequences of behavioural deviations. Determining when such practices provide sufficient value to justify their costs remains an important empirical question.

\section{Conclusions}
\label{sec:conclusions}

Behavioural instruction artifacts may express requirements-related expectations, encode design decisions, and guide the operational behaviour of LLM-based systems. In this paper, we have examined their different forms, relationships with software requirements, and lifecycle, and outlined five research opportunities concerning practitioner perspectives, artifact characterisation, implementation context, requirements recovery and traceability, and the effects of instruction evolution on software quality.

Advancing these research directions requires moving beyond the analysis of instruction artifacts in isolation towards understanding their role within the broader software system. Our vision is to encourage empirically grounded RE approaches that account for the behavioural consequences of instruction changes while recognising that not every instruction requires the same level of engineering oversight. Such approaches could help practitioners make more informed decisions about how LLM-based systems are developed.

\section*{Acknowledgment}
During the preparation of this work the authors used \textit{ChatGPT} to improve the readability of some parts of the manuscript. All content was validated by the authors.


\bibliographystyle{IEEEtran}
\bibliography{lipics-v2021-sample-article}

\begin{thebibliography}{10}
\providecommand{\url}[1]{#1}
\csname url@samestyle\endcsname
\providecommand{\newblock}{\relax}
\providecommand{\bibinfo}[2]{#2}
\providecommand{\BIBentrySTDinterwordspacing}{\spaceskip=0pt\relax}
\providecommand{\BIBentryALTinterwordstretchfactor}{4}
\providecommand{\BIBentryALTinterwordspacing}{\spaceskip=\fontdimen2\font plus
\BIBentryALTinterwordstretchfactor\fontdimen3\font minus \fontdimen4\font\relax}
\providecommand{\BIBforeignlanguage}[2]{{%
\expandafter\ifx\csname l@#1\endcsname\relax
\typeout{** WARNING: IEEEtran.bst: No hyphenation pattern has been}%
\typeout{** loaded for the language `#1'. Using the pattern for}%
\typeout{** the default language instead.}%
\else
\language=\csname l@#1\endcsname
\fi
#2}}
\providecommand{\BIBdecl}{\relax}
\BIBdecl

\bibitem{liang2025prompts}
J.~T. Liang, M.~Lin, N.~Rao, and B.~A. Myers, ``Prompts are programs too! understanding how developers build software containing prompts,'' \emph{Proceedings of the ACM on Software Engineering (FSE)}, vol.~2, pp. 1591--1614, 2025.

\bibitem{tafreshipour2025prompting}
M.~Tafreshipour, A.~Imani, E.~Huang, E.~S. de~Almeida, T.~Zimmermann, and I.~Ahmed, ``Prompting in the wild: An empirical study of prompt evolution in software repositories,'' in \emph{IEEE/ACM 22nd International Conference on Mining Software Repositories (MSR)}.\hskip 1em plus 0.5em minus 0.4em\relax IEEE, 2025, pp. 686--698.

\bibitem{dearstyne2026trace}
K.~R. Dearstyne, A.~D. Rodriguez, and J.~Cleland-Huang, ``Real-world traceability patterns for generative ai systems: With insights from the safa dataset,'' in \emph{Proceedings of the 2nd International Workshop on Requirements Engineering for AI-Powered SoftwarE}, ser. RAISE '26.\hskip 1em plus 0.5em minus 0.4em\relax New York, NY, USA: Association for Computing Machinery, 2026, p. 19–26.

\bibitem{chen2026promptware}
Z.~Chen, C.~Wang, W.~Sun, X.~Liu, J.~M. Zhang, and Y.~Liu, ``Promptware engineering: Software engineering for prompt-enabled systems,'' \emph{ACM Transactions on Software Engineering and Methodology}, 2026.

\bibitem{villamizar2025prompts}
H.~Villamizar, J.~Fischbach, A.~Korn, A.~Vogelsang, and D.~Mendez, ``Prompts as software engineering artifacts: A research agenda and preliminary findings,'' in \emph{International Conference on Product-Focused Software Process Improvement}.\hskip 1em plus 0.5em minus 0.4em\relax Springer, 2025, pp. 470--478.

\bibitem{lahiri2026intentformalization}
\BIBentryALTinterwordspacing
S.~K. Lahiri, ``Intent formalization: A grand challenge for reliable coding in the age of ai agents,'' 2026. [Online]. Available: \url{https://arxiv.org/abs/2603.17150}
\BIBentrySTDinterwordspacing

\bibitem{arora2026delegatedautonomy}
C.~Arora, A.~Vogelsang, and A.~Sharma, ``Specifying the delegated-autonomy boundary: Requirements engineering for agentic ai,'' in \emph{Proceedings of the 41st IEEE/ACM International Conference on Automated Software Engineering}, ser. ASE '26.\hskip 1em plus 0.5em minus 0.4em\relax New York, NY, USA: Association for Computing Machinery, 2026, p. 4585–4589.

\bibitem{luo2026immigrantfood}
{Luo, Yiwei and contributors}, ``{immigrant-food-framing}: Synthetic review generation,'' \url{https://github.com/yiweiluo/immigrant-food-framing/blob/main/1_DATA_PREPROCESSING/1_get_synthetic_reviews.py}, gitHub repository, accessed 2026-11-15.

\bibitem{openai2026agents}
{OpenAI}, ``{OpenAI Agents SDK}: Python examples,'' \url{https://github.com/openai/openai-agents-python}, gitHub repository, accessed 2026-11-15.

\bibitem{crewai2026examples}
{CrewAI}, ``{CrewAI Examples}: Agent configuration,'' \url{https://github.com/crewAIInc/crewAI-examples/blob/main/crews/screenplay_writer/config/agents.yaml}, gitHub repository, accessed 2026-11-15.

\bibitem{patkar2024challenges}
N.~Patkar, A.~Fedosov, and M.~Kropp, ``Challenges and opportunities for prompt management: Empirical investigation of text-based genai users,'' \emph{Mensch und Computer 2024-Workshopband}, pp. 10--18\,420, 2024.

\bibitem{pister2024promptset}
K.~Pister, D.~J. Paul, I.~Joshi, and P.~Brophy, ``Promptset: A programmer’s prompting dataset,'' in \emph{1st International Workshop on Large Language Models for Code (LLM4Code)}.\hskip 1em plus 0.5em minus 0.4em\relax ACM, 2024, pp. 62--69.

\bibitem{sharma2026promptpexautomatictestgeneration}
\BIBentryALTinterwordspacing
R.~K. Sharma, J.~D. Halleux, S.~Barke, D.~Grossman, and B.~Zorn, ``Promptpex: Automatic test generation for language model prompts,'' 2026. [Online]. Available: \url{https://arxiv.org/abs/2503.05070}
\BIBentrySTDinterwordspacing

\end{thebibliography}

\end{document}